\documentclass[11pt]{article}
\usepackage[T1]{fontenc}
\usepackage{lmodern}
\usepackage{microtype}
\usepackage{amsmath,amssymb,amsthm,mathtools}
\usepackage{mathrsfs}
\usepackage{geometry}
\usepackage{natbib}
\usepackage[dvipsnames]{xcolor}
\usepackage[colorinlistoftodos]{todonotes}
\usepackage{algorithm}
\usepackage{algpseudocode}
\usepackage{setspace}
\usepackage{appendix}
\usepackage{lineno}

\usepackage{authblk}
\renewcommand\Affilfont{\small}
\makeatletter
\renewcommand\AB@affilsepx{%
    \protect\\[0.5em]\protect\Affilfont
}
\makeatother
\usepackage{tocloft}
\definecolor{linkblue}{HTML}{2F4D66}
\usepackage[
    colorlinks=true,
    allcolors=linkblue
]{hyperref}

\newtheorem{theorem}{Theorem}
\newtheorem{proposition}{Proposition}

\newtheorem{assumption}{Assumption}
\theoremstyle{definition}
\newtheorem{definition}{Definition}
\theoremstyle{remark}
\newtheorem{remark}{Remark}
\newtheorem{example}{Example}

\newcommand{\eps}{W}
\newcommand{\B}{\mathcal{B}}
\newcommand{\F}{\mathcal{F}}
\newcommand{\Z}{\mathbb{Z}}

\newcommand{\mcD}{\mathcal{D}}
\newcommand{\mcU}{\mathcal{U}}

\newcommand{\mcF}{\mathcal{F}}
\newcommand{\mcW}{\mathcal{W}}

\newcommand{\D}{\mathcal{D}}

\newcommand{\R}{\mathbb{R}}

\DeclareMathOperator{\E}{\mathbb{E}}

\DeclarePairedDelimiterX{\infdivx}[2]{(}{)}{%
  #1\;\delimsize\|\;#2%
}

\newcommand{\norm}[1]{\left\lvert#1\right\rvert}

\theoremstyle{plain}

\title{Debiasing Functions of Multiple \\Private Statistics in Postprocessing\\
\vspace{0.5cm}}

\author[1]{\textsc{Elbert Du}}
\author[2]{\textsc{Brian Finley}}
\author[3]{\textsc{Grigory Franguridi}}

\affil[1]{Harvard University}
\affil[2]{U.S. Census Bureau\footnote{Works (articles, reports, speeches, software, etc.) created by U.S. Government employees are not subject to copyright in the United States, pursuant to 17 U.S.C. §105. International copyright, 2026, U.S. Department of Commerce, U.S. Government. Any opinions and conclusions expressed herein are those of the authors and do not reflect the views of the U.S. Census Bureau.}}
\affil[3]{Center for Economic and Social Research, University of Southern California}

\date{\today}

\begin{document}

\maketitle

\begin{abstract}
Under differential privacy, it is natural to estimate a function $F$ of statistics $X_1,...,X_p$ by plugging noisy versions of these statistics into $F$.
This plug-in estimator, however, can be severely biased.
We show that an unbiased estimator can often be obtained by plugging the noisy statistics into a function $\widehat{F}$ constructed by applying a sequence of univariate debiasing operators to $F$.
This allows unbiased estimators for complex functions to be derived from simple univariate debiasing operators, many of which already exist for the noise distributions used in differential privacy.
Our results hold for statistics queried sequentially through additive privacy mechanisms.
We allow each statistic's noise distribution to be chosen adaptively based on earlier releases and allow a limited form of adaptivity in the choice of queries.
We show that unbiased estimators need not exist under unrestricted adaptivity, motivating our adaptivity restriction.
We also derive new univariate debiasing operators for staircase, Tulap, and discrete Gaussian noise, with explicit truncation error bounds where the operators involve infinite series.
Our estimators are computed in postprocessing and so can be used with no further privacy loss or data access.
\end{abstract}

\newpage

\tableofcontents

\newpage

\section{Introduction}

Suppose that one wants to learn a real-valued function $F(X_1(d),...,X_p(d))$ of a dataset $d$ protected by differential privacy (DP). For example, the $X_k(d)$ might be counts of records in various groups while $F$ gives the proportion of records in group $1$. DP is enforced by the random perturbation of all queries on $d$, so let $W_i$ denote a random noise variable and suppose that the analyst can observe only noisy versions of the argument queries $\tilde{X_i} = X_i(d) + W_i$. For nonlinear $F$, the obvious plug-in estimator $F(\tilde{X}_1,...,\tilde{X}_p)$ can fail to be integrable and is typically biased even when integrability holds. For a stark example of such difficulties in the univariate case $F(z)=1/z$ and a discussion of the benefits of unbiasedness, see Section 1 of \citet{CalmonEtAl2025Debiasing}. In this paper, we develop methods to remove this bias.

A vast literature addresses this problem by deriving what we call \emph{debiasing operators}.
A debiasing operator is a mapping from a family of functions $f$ to a family of estimators $\widehat{f}$ such that, with noise $W$ drawn from a particular distribution, $\widehat{f}(z + W)$ is unbiased for $f(z)$.
In the DP literature, \cite{HillebrandEtAl2023unbiased} develop unbiased estimators for polynomials $f$ when the privacy noise follows a Laplace distribution. \cite{CalmonEtAl2025Debiasing} develop estimators for a wider class of univariate $f$ -- twice-differentiable tempered distributions -- under the same Laplace-distributed privacy noise. \cite{HillebrandEtAl2026} develop estimators for a broad class of multivariate $f$ when the noise variables follow independent discrete Laplace distributions. The statistical literature derives debiasing operators for a large set of univariate functions $f$ and noise distributions used in DP, including Gaussian \citep[e.g.,][]{WashioEtAl1956,stefanski1989}, Laplace \citep{WangEtAl2012,PikeRen2014Laplace}, and uniform \citep{novak1986unsmoothing} distributions. We refer to \cite{VoinovNikulin1993} for a thorough treatment of unbiased estimation in classical statistics and its appendix for detailed tables of unbiased estimators and references.

Despite this literature, many cases of the generic debiasing problem under DP remain outstanding. One feature of DP is that different noise distributions can be used for different arguments of $F$. For example, it is natural for real-valued arguments to have Laplace (or Gaussian) noise while integer-valued arguments instead take discrete Laplace (or discrete Gaussian) noise. Further, DP permits adaptivity: when queries are submitted sequentially, each query and its noise distribution can be chosen as a function of any noisy statistics observed earlier. Both of these features complicate the application of existing debiasing results to the general DP setting.

In our Theorem~\ref{thm:DebiasDependent}, we provide a simple debiasing result that allows the arguments of $F$ to have different, adaptively chosen noise distributions. It also allows these arguments themselves, as well as $F$, to be chosen according to a restricted form of adaptivity. The result debiases $F$ one argument at a time by fixing all the other arguments and applying the appropriate debiasing operator to the resulting function of a single argument. Doing this to each argument in sequence yields an unbiased estimator. This reduction of the multi-argument debiasing problem to a sequence of smaller debiasing problems allows us to flexibly build up unbiased estimators from the ``primitive'' debiasing operators for simpler functions found in the literature. We also develop primitive debiasing operators for classes of univariate functions with three noise distributions commonly used in DP: the staircase distribution, the Tulap distribution, and the discrete Gaussian distribution.

The remainder of the paper is organized as follows.
Section \ref{sec:setting} establishes the statistical setting and notation.
Section \ref{sec:DebiasMultiarg} establishes the impossibility of debiasing arbitrary adaptively chosen queries and proves our main theorem on debiasing via the composition of debiasing operators under a restricted form of adaptivity.
Section \ref{sec:primDebias} derives primitive debiasing operators for commonly used noise distributions.
Section \ref{sec:conclusion} concludes. Appendix \ref{app:known} catalogs debiasing operators from the literature for several noise distributions used in DP. This includes material from the statistics literature that we believe is new to the DP literature, such as a debiasing operator for the uniform distribution and a larger class of functions that can be debiased under Laplace noise than shown by \cite{CalmonEtAl2025Debiasing}.

\subsection{Key Takeaways}
\begin{enumerate}
    \item We show that the composition of several simple primitive debiasing operators debiases multivariate estimands under full adaptivity in the choice of noise distribution and restricted adaptivity in the choice of estimand.
    \item We show that unrestricted adaptivity in the choice of estimand can prohibit unbiased estimation altogether.
    \item We derive primitive debiasing operators for several important noise distributions and highlight others from the statistics literature.
\end{enumerate}

\section{Setting and Notation}\label{sec:setting}
Let $d\in\mcD$ be a fixed database that an analyst wants to query. This data, however, is held by a curator who enforces a differential privacy guarantee. 

\begin{definition}[Differential privacy]
For $\epsilon\geq 0$ and $0\leq\delta<1$, a randomized
mechanism $M$ is $(\epsilon,\delta)$-differentially private if,
for every pair of neighboring databases $d\sim d'$ and every
measurable set $A$ of possible outputs,
\[
    \Pr\{M(d)\in A\}
    \leq e^\epsilon \Pr\{M(d')\in A\}+\delta.
\]
\end{definition}

In each of up to $K$ steps, the curator allows the analyst to submit a step-specific additive mechanism which publishes the observable noisy statistic $\tilde{X}_k = X_k(d) + W_k$. Here, $X_k$ is a query function and $W_k$ is a noise variable. Each step's mechanism satisfies a step-specific $(\epsilon_k, \delta_k)$-DP guarantee. The DP literature contains a variety of composition results which allow the curator to aggregate the step-specific privacy guarantees into an overall $(\epsilon, \delta)$-DP guarantee for the joint mechanism $M(d) = (\tilde{X}_k)_{k=1}^K$. The curator rejects any submissions from the analyst that would violate this overall privacy guarantee.

In general, the analyst is allowed to choose their submissions adaptively. Denote the observed history of noisy statistics up to step $k$ by $H_{k} = (\tilde{X}_j)_{j<k}$ and use $\mcW_k$ to denote the history-conditional distribution of $W_k$: $W_k | H_{k} \sim \mcW_k$. Adaptivity means that the analyst can choose the mechanism in step $k$ -- both the query $X_k$ and the distribution $\mcW_k$ -- as a function of $H_{k}$.\footnote{To allow a random choice of query and distribution, we can simply add draws of data-independent, mutually independent observable random variables $R_k$ to the end of each step (as well as an initial draw $R_0$ for the first step) and let $(X_k,\mcW_k)$ remain a deterministic function of the augmented history $H_k = (R_0, (\tilde{X}_j, R_j)_{j<k})$.}

Various composition results exist for use by the curator under different levels of adaptivity. Classical adaptive composition gives the overall privacy guarantee $(\sum_{k=1}^K \epsilon_k, \sum_{k=1}^K \delta_k)$ allowing adaptivity in the queries and noise distributions as long as the step-specific privacy guarantees $(\epsilon_k,\delta_k)_{k=1}^K$ are fixed in advance \citep{DMNS06,DRS10}. More recent work allows composition under adaptivity in the step-specific privacy guarantees, as well. In this fully adaptive setting, \cite{RogersEtAl2016PrivOdometer} introduce privacy filters, which enforce an overall privacy budget, and privacy odometers, which bound accumulated privacy loss. \cite{WhitehouseEtAl2023FullAdapt} sharpen these results.

Suppose that the analyst wants to learn some function $F$ of some of the submitted queries. With the real-valued function $F$ and indices $1\le i_1<\cdots<i_p\le K$, our estimand is $F(X_{i_1}(d),..., X_{i_p}(d))$. The function $F$ may also be chosen adaptively without violating differential privacy, and so $F$ is also a random variable. Due to the noise added to the observable noisy statistics, the plug-in estimator $F(\tilde{X}_{i_1},..., \tilde{X}_{i_p})$ may be substantially biased. In this paper, we study ways to obtain a frequentist estimator $\widehat{F}(\tilde{X}_{i_1},..., \tilde{X}_{i_p})$ which is unbiased for $F(X_{i_1}(d),..., X_{i_p}(d))$ while allowing for as much of the adaptivity permitted by DP as possible. 

With the function $F$ and the queries $(X_k)_{k \leq K}$ being random variables, we must take care to define unbiasedness conditional on these variables to mirror the usual frequentist notion of unbiasedness for a fixed estimand. Ultimately, then, the following is our unbiasedness criterion for $\widehat{F}$.
\begin{align}
   \text{For all }d\in \D,\text{ }\E[&\widehat{F}(\tilde{X}_{i_1},..., \tilde{X}_{i_p}) | F, X_{i_1},\ldots,X_{i_p}]
    = F\bigl(X_{i_1}(d),\ldots,X_{i_p}(d)\bigr) \text{ almost surely}.
\end{align}

However, in practice, we will show that such an estimator $\widehat{F}$ cannot necessarily be computed by the analyst under the full adaptivity allowed by DP. We go more in-depth about this limitation and how we can deal with it in the next section.

\section{Composition of Debiasing Operators}\label{sec:DebiasMultiarg}

Subject to restrictions on the level of adaptivity in the choice of queries and function $F$, our main result is that we can debias $F(X_{i_1}(d),..., X_{i_p}(d))$ by sequentially applying relatively simple ``primitive'' debiasing operators to each coordinate of $F$.

A primitive debiasing operator $\mcU_\mcW$ acts on a function $f$ of a single argument $z$ such that, with the noise variable $W \sim \mcW$, $(\mcU_\mcW f)(z + W)$ is unbiased for $f(z)$. Intuitively, the operator transforms $f$ into a function that can take a noisy argument without creating bias. More formally, the primitive debiasing operator $\mcU_\mcW$ satisfies the following unbiasedness criterion.
\begin{align}
    \E_{W\sim \mcW}[(\mcU_\mcW f)(z+W)]=f(z) \text{ for all $f \in \mcF_\mcW$ and admissible $z$.}
\end{align}
Here, $z$ is admissible if $f(z)$ exists, $(\mcU_\mcW f)(z+W)$ exists almost surely, $\mcF_\mcW$ is a set of functions which can be debiased by the operator, and the above expectation exists and is finite.

To apply these operators to individual coordinates of a function $f(z_1,...,z_p)$, we define a coordinatewise version of $\mcU_\mcW$. For a noise distribution $\mcW$, we obtain the coordinatewise operator $\mcU_\mcW^j$ in two steps. First, we  fix all but the $j^\text{th}$ argument of $f$, resulting in a function only of argument $j$. To this function, we then apply the primitive debiasing operator $\mcU_\mcW$. Formally,
\begin{align}
    (\mcU_\mcW^j f)(z_1, ..., z_p) = \left[
        \mcU_{\mcW}
        \bigl(u \mapsto
          f(z_1,\ldots,z_{j-1},u,z_{j+1},\ldots,z_p)
        \bigr)
    \right](z_j).
\end{align}

To obtain $\widehat{F}$, and especially to do so by simply composing these coordinatewise debiasing operators, we limit the degree of adaptivity in the choice of the functions involved in our estimand. Specifically, we assume in the following theorem that $F$ and $(X_{i_1},\ldots,X_{i_p})$ are determined exclusively by the history preceding all of the involved queries, $H_{i_1}$. That is, conditional on $H_{i_1}$, these functions are fixed. We do not impose any such restriction on the adaptivity of the conditional noise distributions, however; for all $k$, $\mcW_k$ and its debiasing operator $\mcU_{\mcW_k}$ can be determined by the entire history $H_k$. This level of adaptivity still allows, for example, the use of $H_{i_1}$ to determine whether to estimate a particular quantity among certain subpopulations in the data. By allowing adaptivity of the noise distributions, as well, it allows an analyst to flexibly determine which queries should receive a larger share of the overall privacy budget.

Limiting adaptivity like this averts complications that arise due to unbiasedness being conditional on the chosen estimand. If, for example, $X_{i_2}$ is allowed to depend arbitrarily on $\tilde{X}_{i_1}$, then the distribution of the latter conditional on $X_{i_2}$ can be complicated to the point of barring unbiased estimation entirely. The following example presents an extreme case of this phenomenon, where conditioning on $X_{i_2}$ fixes $\tilde{X}_{i_1}$ completely.

\begin{example}[Impossibility from Adaptivity]
    Let $F(z_1,z_2)=z_1+z_2$ be fixed, let $X_1:\mathcal{D} \rightarrow \R$ be an arbitrary nonconstant function, and let $\mcW_1$ have a positive density almost everywhere over $\R$. Adaptively choose $X_2$ to simply be the constant function $X_2(d) = \tilde{X}_1$. Let $W_2 = 0$, making $\tilde{X}_2 = X_2(d) + W_2 = \tilde{X}_1$. If we require that our estimator be unbiased conditional on the choice of query $X_2$, then $\widehat{F}(\tilde{X}_1,\tilde{X}_2)$ is unbiased only if, for any $d \in \mcD$
    \begin{align}
        \E[\widehat{F}(\tilde{X}_1,\tilde{X}_2)|X_2]
        = \widehat{F}(\tilde{X}_1,\tilde{X}_1)
        = F({X}_1(d),\tilde{X}_1)
        = X_1(d)+\tilde{X}_1
        \text{ almost surely.}
    \end{align}
    If $\widehat{F}$ satisfies the above, however, then $\widehat{F}(\tilde{X}_1,\tilde{X}_1) = X_1(d) + \tilde{X}_1 = 2\tilde{X}_1 - W_1$. Unbiased estimation in this case is impossible, intuitively because this estimator requires knowledge of the unobservable $W_1$. Formally, with $h(z) = \widehat{F}(z,z) - z$, unbiased estimation implies that $h(X_1(d) + w) = X_1(d)$ for almost all $w \in \R$ and therefore that $h(z) = X_1(d)$ for almost all $z\in \R$ and any given $d$. This yields a contradiction for any two datasets $d_0$ and $d_1$ such that $X_1(d_0) \neq X_1(d_1)$. 
\end{example}

Before stating our main result, we note that a decision based on $H_{i_1}$ to skip an unbiased estimation problem altogether (e.g., forgoing any subpopulation analysis) can be accommodated within our framework by creating a trivially debiased estimand that incurs no privacy loss. We can then simply ignore the result when we intend it to represent a skipped analysis. For example, in the event of a skip, we could let $F$ and $(X_{i_1},...,X_{i_p})$ all be the zero function and $\mcW_{i_1},...,\mcW_{i_p}$ all be the degenerate distribution with point mass at zero. With the identity being this noise distribution's primitive debiasing operator, Theorem~\ref{thm:DebiasDependent} yields a $\widehat{F}$ that simply equals the zero function in the event of a skip.

We impose the following assumption.

\begin{assumption}\label{as:main-theorem}
Define $G_0=F$, $G_j=\mcU_{\mcW_{i_j}}^jG_{j-1}$ for all $j\in \{1,\ldots,p\}$, and $\widehat{F}=G_p$.
The following hold for all $d \in \mcD$.
    \begin{enumerate}
    \item $F$ and
$X_{i_1},\ldots,X_{i_p}$ are measurable with respect to
$H_{i_1}$, and each $\mcW_{i_j}$ and its debiasing operator are measurable with respect to $H_{i_j}$.
        \item $\widehat{F}(\tilde{X}_{i_1},\ldots,\tilde{X}_{i_p})$
    is integrable.
    \item For each $j=1,\ldots,p$, the function
    \[
        u\longmapsto G_{j-1}\bigl(
            \tilde{X}_{i_1},\ldots,\tilde{X}_{i_{j-1}},
            u,X_{i_{j+1}}(d),\ldots,X_{i_p}(d)
        \bigr)
    \]
    almost surely belongs to $\mcF_{\mcW_{i_j}}$ and $X_{i_j}(d)$ is admissible for this function under $\mcW_{i_j}$.
    \end{enumerate}
\end{assumption}

This assumption, in short, states that each of the noise distributions has a known debiasing operator, all of the necessary expectations are well-defined, and applying the coordinatewise debiasing operators for the first $j-1$ arguments results in a function that can be debiased with respect to argument $j$. Our main result is as follows.

\begin{theorem}
\label{thm:DebiasDependent}
Suppose that Assumption \ref{as:main-theorem} holds. Note that
\[
    \widehat{F}
    =
    \bigl(
        \mcU_{\mcW_{i_p}}^{p}\circ\cdots\circ
        \mcU_{\mcW_{i_1}}^{1}
    \bigr)F.
\]
Then
\[
    \E\!\left[
        \widehat{F}(\tilde{X}_{i_1},\ldots,\tilde{X}_{i_p})
        \,\middle|\,F,X_{i_1},\ldots,X_{i_p}
    \right]
    =
    F\bigl(X_{i_1}(d),\ldots,X_{i_p}(d)\bigr)
    \quad\text{almost surely}.
\]
\end{theorem}

\begin{proof}
Write
\[
    x_j=X_{i_j}(d), \qquad Y_j=\tilde{X}_{i_j},
    \qquad j=1,\ldots,p,
\]
and define
\[
    \mathscr H_k=\sigma(H_k),
    \qquad
    \mathscr A=\sigma(F,X_{i_1},\ldots,X_{i_p}).
\]
We have
\[
    \mathscr A\subseteq\mathscr H_{i_1}
    \subseteq\mathscr H_{i_j},
    \qquad j=1,\ldots,p.
\]
Set
\[
    Z_0=F(x_1,\ldots,x_p),
    \qquad
    Z_j=G_j(Y_1,\ldots,Y_j,x_{j+1},\ldots,x_p),
    \quad j=1,\ldots,p.
\]
Note that $Z_p=\widehat{F}(Y_1,\ldots,Y_p)$ is integrable.

We show by backward induction that, for each $j=1,\dots,p$,
\begin{equation}
    \E[Z_j\mid\mathscr H_{i_j}]=Z_{j-1}
    \quad\text{almost surely},
    \label{eq:DebiasConditionalStep}
\end{equation}
and that $Z_{j-1}$ is integrable.
Suppose that $Z_j$ is integrable. Conditional on $\mathscr H_{i_j}$,
the function
\[
    g_j(u)
    =
    G_{j-1}(Y_1,\ldots,Y_{j-1},u,x_{j+1},\ldots,x_p),
\]
the value $x_j$, and the noise distribution and operator
$\mcW_{i_j}$ and $\mcU_{\mcW_{i_j}}$ are fixed.
Here the realized history is held fixed when the operator acts on the argument $u$. By definition,
\[
    Z_j=(\mcU_{\mcW_{i_j}}g_j)(x_j+W_{i_j}).
\]
Since $W_{i_j}\mid\mathscr H_{i_j}\sim\mcW_{i_j}$, we have
\[
    \E[Z_j\mid\mathscr H_{i_j}]
    =g_j(x_j)
    =Z_{j-1}
    \quad\text{almost surely}.
\]
Moreover,
\[
    \E|Z_{j-1}|
    =
    \E\bigl|\E[Z_j\mid\mathscr H_{i_j}]\bigr|
    \leq \E|Z_j|
    <\infty,
\]
completing the backward induction.

Because $\mathscr A\subseteq\mathscr H_{i_j}$, \eqref{eq:DebiasConditionalStep} implies
\[
    \E[Z_j\mid\mathscr A]
    =
    \E[Z_{j-1}\mid\mathscr A],
    \qquad j=1,\ldots,p.
\]
Iterating and using the $\mathscr A$-measurability of $Z_0$, we obtain
\[
    \E\!\left[
        \widehat{F}(\tilde{X}_{i_1},\ldots,\tilde{X}_{i_p})
        \,\middle|\,F,X_{i_1},\ldots,X_{i_p}
    \right]
    =
    \E[Z_p\mid\mathscr A]
    =
    Z_0
    =
    F(X_{i_1}(d),\ldots,X_{i_p}(d))
    \quad\text{almost surely}.
\]
This completes the proof.
\end{proof}

\section{Primitive Debiasing Operators for Selected Distributions}\label{sec:primDebias}

In this section, we discuss debiasing polynomial targets and then develop new primitive debiasing operators for the staircase, Tulap, and discrete Gaussian distributions. We also collect debiasing operators from the literature in Appendix~\ref{app:known}, covering four other distributions that are used in DP theory: the Laplace, discrete Laplace, Gaussian, and uniform distributions. Several of these results are drawn from the statistics literature and may be new to the reader.

For a target function $f$ and a noise distribution $\mcW$, we denote for brevity
\begin{align*}
    \widehat{f}(\cdot) = \mcU_\mcW f(\cdot).
\end{align*}
Therefore, $\widehat{f}$ is a debiased estimator of $f$ in the sense that $\E|\widehat{f}(x+\eps)|<\infty$ and
\[
\E [\widehat{f}(x+\eps)]=f(x)
\]
for all $x$ in the domain of $f$.

The class of estimands $f$ that admits debiasing generally depends on the noise distribution.
However, when the target estimand $f$ is a polynomial function, debiasing is possible for any noise distribution with a sufficient number of moments, as outlined, for example, in \citet{CalmonEtAl2025Debiasing}.
In this case, the debiased estimator is also a polynomial of (at most) the same order and is given by a linear combination of \emph{Appell polynomials} associated with the noise distribution \citep[Definition~2.3, Proposition 2.7]{ta}.
The coefficients of these polynomials depend only on the moments of the noise distribution.

Specifically, suppose $f(x)=\sum_{j=0}^d\beta_jx^j$ and denote $m_r=\E[\eps^r]$, for $r \in \{0,1,2,\dots\}$.
Then the unique debiased polynomial $\widehat{f}(y)=\sum_{j=0}^d\gamma_jy^j$ can be obtained via the recursion
\begin{equation}\label{eq:poly}
 \gamma_d=\beta_d,\qquad
 \gamma_j=\beta_j-\sum_{k=j+1}^d\binom{k}{j}m_{k-j}\gamma_k,
 \quad j=d-1,\ldots,0.
\end{equation}
To see this, notice that matching coefficients on $x^j$ in the equation $\E[\widehat{f}(x+\eps)]=f(x)$ yields the upper-triangular system of equations
\[
    \sum_{k=j}^d \binom{k}{j}m_{k-j}\gamma_k=\beta_j, \quad j=0,\dots,d,
\]
see, e.g., the proof of Theorem~22 in \citet{CalmonEtAl2025Debiasing}.
Using $m_0=1$, we obtain \eqref{eq:poly}.

For the first four monomials, their debiased estimators can be succinctly expressed in terms of the cumulants $\kappa_r$ of $\eps$, defined by $\log\E[e^{t\eps}]=\sum_{r\ge1}\kappa_r t^r/r!$, e.g., $\kappa_1=m_1$, $\kappa_2=m_2-m_1^2$, $\kappa_3=\E[(\eps-m_1)^3]$, and $\kappa_4=\E[(\eps-m_1)^4]-3\kappa_2^2$.
These estimators are given in Table~\ref{tab:polynomial-debiasing}.

\begin{table}
\centering
\begin{tabular}{c|l}
$f(x)$ & $\widehat{f}(y)$ \\ \hline
$x$   & $u$ \\
$x^2$ & $u^2-\kappa_2$ \\
$x^3$ & $u^3-3\kappa_2u-\kappa_3$ \\
$x^4$ & $u^4-6\kappa_2u^2-4\kappa_3u+3\kappa_2^2-\kappa_4$
\end{tabular}
\caption{Unbiased estimators of polynomials, where $u=y-\kappa_1$.}
\label{tab:polynomial-debiasing}
\end{table}

\subsection{Staircase Distribution}

\citet{gv} introduced the staircase distribution and proved its optimality at minimizing a large class of loss functions for real-valued queries.

Let $\eps$ have the centered, unit-scale staircase density
\begin{equation}\label{eq:density}
 p_\gamma(u)=
 \begin{cases}
 A_\gamma b^k,&|u|\in[k,k+\gamma),\\
 A_\gamma b^{k+1},&|u|\in[k+\gamma,k+1),
 \end{cases}
 \qquad k=0,1,\ldots,
\end{equation}
with known $b\in(0,1)$ and $\gamma\in[0,1]$. Write
\[
 d=\gamma+b(1-\gamma),\qquad
 A_\gamma=\frac{1-b}{2d},\qquad
 \alpha=-\log b,\qquad \kappa=\frac{b}{(1-b)^2}.
\]
The case $\gamma=1/2$ is the untruncated Tulap noise.

Define the entire function
\begin{equation}\label{eq:V}
 V(z)=\frac{\sinh(\gamma z)+b\sinh((1-\gamma)z)}{dz},
 \qquad V(0)=1.
\end{equation}
Integrating \eqref{eq:density} and summing geometric series gives
\begin{equation}\label{eq:mgf}
 M_\eps(z):=\E e^{z\eps}
 =\frac{(1-b)^2}{1-2b\cosh z+b^2}\,V(z),
 \qquad |\operatorname{Re}z|<\alpha.
\end{equation}
In particular, $\E e^{t|\eps|}<\infty$ for $0\le t<\alpha$.
Define the coefficients $a_n$ and their convergence radius $R>0$ by
\begin{equation}\label{eq:coefficients}
 \sum_{n=0}^{\infty}a_n z^{2n}
 =\frac{1}{M_\eps(z)}
 =\frac{1-2\kappa(\cosh z-1)}{V(z)}
 \qquad\text{near }z=0.
\end{equation}
These coefficients are explicit: with
\[
 v_j=\frac{\gamma^{2j+1}+b(1-\gamma)^{2j+1}}{d(2j+1)!}
 \quad(j\ge1),
\]
coefficient matching in \eqref{eq:coefficients} gives the finite recursion
\begin{equation}\label{eq:recursion}
 a_0=1,\qquad
 a_n=-\frac{2\kappa}{(2n)!}-\sum_{j=1}^{n}v_j a_{n-j}
 \quad(n\ge1).
\end{equation}

For $\tau>0$, define the class of functions with exponentially bounded derivatives
\begin{equation}\label{eq:class}
 \F_\tau=
 \left\{f\in C^\infty(\R):
 \sup_{\substack{k\ge0\\x\in\R}}
 \frac{|f^{(k)}(x)|}{\tau^k e^{\tau|x|}}<\infty\right\}.
\end{equation}

\begin{theorem}\label{thm:staircase-main}
For every $0<\tau<\min\{\alpha,R\}$ and $f\in\F_\tau$, a debiased estimator is given by
\begin{equation}\label{eq:staircase-inverse}
 \widehat{f}(y) = f(y) + \sum_{n=1}^{\infty}a_n f^{(2n)}(y),\qquad y\in\R.
\end{equation}
\end{theorem}

\begin{proof}
Choose $C<\infty$ such that $|f^{(k)}(x)|\le C\tau^k e^{\tau|x|}$ for every $k\ge0$ and $x\in\R$.
Since $\tau<R$,
\[
 S_\tau:=\sum_{n\ge0}|a_n|\tau^{2n}<\infty,\qquad
 |\widehat{f}(y)|\le CS_\tau e^{\tau|y|}.
\]
Because $\tau<\alpha$, this proves
$\E|\widehat{f}(x+\eps)|\le CS_\tau e^{\tau|x|}
\E e^{\tau|\eps|}<\infty$.
Taylor's theorem and the derivative bound give, for every $u \in \R$,
\[
 f^{(2n)}(x+u)
 =\sum_{k=0}^{\infty}\frac{f^{(2n+k)}(x)}{k!}u^k.
\]
Indeed, the remainder after order $K$ is bounded by
$C\tau^{2n}e^{\tau(|x|+|u|)}
(\tau|u|)^{K+1}/(K+1)!$, which tends to zero. Moreover,
\begin{align}
 \sum_{n,k\ge0}|a_n|
 \frac{|f^{(2n+k)}(x)|}{k!}\E|\eps|^k
 &\le Ce^{\tau|x|}
 \left(\sum_{n\ge0}|a_n|\tau^{2n}\right)
 \left(\sum_{k\ge0}\frac{\tau^k\E|\eps|^k}{k!}\right)\notag\\
 &=Ce^{\tau|x|}S_\tau\,\E e^{\tau|\eps|}<\infty.
 \label{eq:absolute}
\end{align}
Hence, we can interchange the expectation and summation, and regroup terms.

Let $m_k=\E\eps^k$. Symmetry gives $m_{2j+1}=0$. Coefficient matching in $(1/M_\eps(z))M_\eps(z)=1$ yields
\[
 \sum_{n=0}^{\ell}
 a_n\frac{m_{2(\ell-n)}}{[2(\ell-n)]!}
 =\mathbf 1_{\{\ell=0\}}.
\]
Using this identity and \eqref{eq:absolute},
\begin{align*}
 \E \widehat{f}(x+\eps)
 &=\sum_{n,j\ge0}a_n\frac{m_{2j}}{(2j)!}
                 f^{(2n+2j)}(x)
         =\sum_{\ell\ge0}f^{(2\ell)}(x)
       \sum_{n=0}^{\ell}a_n
       \frac{m_{2(\ell-n)}}{[2(\ell-n)]!}
        =f(x).
\end{align*}
\end{proof}

\noindent\textbf{Implementation}.
For an integer $N\ge0$, define
\begin{align}\label{eq:staircase-approx}
 \widehat{f}_N(y)=\sum_{n=0}^{N}a_n f^{(2n)}(y).
\end{align}

\begin{proposition}[Truncation bound]\label{prop:truncation}
Let $f\in\F_\tau$ with $0<\tau<\min\{\alpha,R\}$. Fix $y\in\R$ and
suppose a known $B_y>0$ satisfies
\begin{equation}\label{eq:staircase-envelope}
 |f^{(2n)}(y)|\le B_y\tau^{2n}\qquad(n\ge0).
\end{equation}
Choose $\rho>\tau$ such that $V(\rho)<2$, and define
\[
 K_\rho=\frac{1+2\kappa(\cosh\rho-1)}{2-V(\rho)}.
\]
Then, for every integer $N\ge0$,
\begin{equation}\label{eq:staircase-bound}
 |\widehat{f}(y)-\widehat{f}_N(y)|
 \le B_yK_\rho\left(\frac{\tau}{\rho}\right)^{2(N+1)}.
\end{equation}
\end{proposition}

\begin{proof}
Define nonnegative coefficients by
\[
 u_0=1,\qquad
 u_n=\frac{2\kappa}{(2n)!}+\sum_{j=1}^{n}v_j u_{n-j}
 \quad(n\ge1).
\]
Induction using \eqref{eq:recursion} gives $|a_n|\le u_n$. Their
generating function, initially interpreted as a formal series, is
\[
 \sum_{n\ge0}u_n z^{2n}
 =\frac{1+2\kappa(\cosh z-1)}
        {1-\sum_{j\ge1}v_jz^{2j}}.
\]
Since $\sum_{j\ge1}v_j\rho^{2j}=V(\rho)-1<1$, expansion of the
denominator as a geometric series has nonnegative terms and converges
at $\rho$. Therefore
\[
 \sum_{n\ge0}|a_n|\rho^{2n}
 \le\sum_{n\ge0}u_n\rho^{2n}=K_\rho.
\]
The envelope \eqref{eq:staircase-envelope} now gives
\begin{align*}
 |\widehat{f}(y)-\widehat{f}_N(y)|
 &\le B_y\sum_{n>N}|a_n|\tau^{2n}
 \le B_y\left(\frac{\tau}{\rho}\right)^{2(N+1)}
           \sum_{n>N}|a_n|\rho^{2n}
 \le B_yK_\rho\left(\frac{\tau}{\rho}\right)^{2(N+1)}.
\end{align*}
\end{proof}

One may take $B_y=Ce^{\tau|y|}$ when the derivative constant $C$ in
the proof of Theorem~\ref{thm:staircase-main} is known. For a desired truncation
tolerance $\eta>0$, it suffices to choose
\begin{equation}\label{eq:N}
 N=\max\left\{0,
 \left\lceil\frac{\log(B_yK_\rho/\eta)}
                   {2\log(\rho/\tau)}\right\rceil-1\right\},
\end{equation}
compute $a_0,\ldots,a_N$ by \eqref{eq:recursion}, and evaluate \eqref{eq:staircase-approx} using derivatives through order $2N$.

\subsection{Tulap Distribution}
The Tulap distribution was introduced in \citet{Awan2018}. \citet{AwanVadhan2023Canon} lay out desiderata that a noise distribution must satisfy to be ``canonical'' for a particular privacy guarantee and show that the Tulap distribution is canonical for $(\epsilon,\delta)$-DP. This distribution comes in two varieties: a truncated version with compact support and an untruncated version with support over the entire real line. Below, we develop debiasing operators for each of these cases.

\subsubsection{The Untruncated Case}

Let
\[
 \eps=L+U,
\]
where the random variables $L$ and $U$ are independent, $U$ has uniform distribution on $[-1/2,1/2]$, and $L$ has discrete Laplace distribution with scale $b \in (0,1)$, i.e.,
\begin{align*}
    \Pr(L=k)=p_k=\frac{1-b}{1+b}b^{|k|},\quad k\in\Z.
\end{align*}
We say that $\eps$ has an untruncated Tulap distribution \citep{Awan2018}.
Write $\alpha=-\log b>0$.
For $p,c\ge0$, define the function class
\begin{equation}\label{eq:F}
 \F_{p,c}=
 \left\{f\in C^1(\R):
 \sup_{y\in\R}\frac{|f'(y)|}{(1+|y|)^p e^{c|y|}}<\infty\right\}.
\end{equation}
Any $f\in\F_{p,c}$ is continuously differentiable and $|f'(y)|\le D(1+|y|)^p e^{c|y|}$ for some finite $D$.
In particular, $\F_{0,0}$ includes all continuously differentiable functions with bounded derivative.
Every polynomial belongs to $\F_{p,0}$ for some $p$, and to $\F_{0,c}$ for every $c>0$.

For $y\in\R$, write
\begin{equation}\label{eq:coordinates}
 n(y):=\left\lfloor y+\frac12\right\rfloor,\qquad
 r(y):=y-n(y)\in[-1/2,1/2).
\end{equation}
Define the linear map $f\mapsto h_f$ by
\begin{equation}\label{eq:h}
 h_f(y)=f(0)+r(y) f'(0)+
 \begin{cases}
  \displaystyle\sum_{j=0}^{n-1} f'(r(y)+j+\tfrac12),&n(y)>0,\\[6pt]
  0,&n(y)=0,\\[3pt]
  \displaystyle-\sum_{j=n}^{-1} f'(r(y)+j+\tfrac12),&n(y)<0.
 \end{cases}
\end{equation}

\begin{theorem}\label{thm:untruncated-tulap-main}
For every $p\ge0$, $0\le c<\alpha$, and $f\in\F_{p,c}$, a debiased estimator is given by
\begin{equation}\label{eq:untruncated-inverse}
 \widehat{f}(y)=h_f(y)-\frac{b}{(1-b)^2}
 \bigl[f'(y+\tfrac12)-f'(y-\tfrac12)\bigr],\qquad y\in\R,
\end{equation}
with $h_f$ defined in \eqref{eq:h}.
\end{theorem}

\begin{proof}
The finite sums in \eqref{eq:h} give the recurrence
\begin{equation}\label{eq:recurrence}
 h_f(y+1)-h_f(y)=f'(y+\tfrac12),\qquad y\in\R.
\end{equation}
Indeed, a unit shift leaves $r(y)$ unchanged and increases $n$ by one;
the signed sum gains precisely the term $f'(r(y)+n+1/2)$, including at
$n=-1$ and $n=0$. On the central interval,
$h_f(r(y))=f(0)+r(y)f'(0)$. At its right endpoint, the expression from the next
interval is $f(0)-f'(0)/2+f'(0)=f(0)+f'(0)/2$, agreeing with the left
limit. The same matching holds at $-1/2$. The recurrence and continuity
of $f'$ propagate this matching to all other half-integers. Hence
$h_f$ is continuous.

Let $H(x)=\int_{x-1/2}^{x+1/2}h_f(t)\,dt$. The recurrence implies
\[
 H'(x)=h_f(x+\tfrac12)-h_f(x-\tfrac12)=f'(x),
 \qquad
 H(0)=\int_{-1/2}^{1/2}[f(0)+tf'(0)]\,dt=f(0).
\]
Therefore,
\begin{equation}\label{eq:tulap-uniform-step}
 \E h_f(x+U)=f(x)\qquad(x\in\R).
\end{equation}

Choose $D<\infty$ such that
$|f'(y)|\le D(1+|y|)^p e^{c|y|}$ for all $y$.
There are $|n|\le |y|+1/2$ terms in \eqref{eq:h}.
When $n\ne0$, every derivative argument in that sum has absolute value
at most $|y|-1/2$. Together with $|r(y)|\le1/2$ and the two
derivative terms in \eqref{eq:untruncated-inverse}, this gives a constant $K<\infty$
such that
\[
 |h_f(y)|+|\widehat{f}(y)|\le K(1+|y|)^{p+1}e^{c|y|}
 \qquad(y\in\R).
\]
Since $|U|\le1/2$ almost surely, for each fixed $x$ there is a finite
constant $K_x$ such that
\begin{equation}\label{eq:integrability}
 \E\bigl[|h_f(x+\eps)|+|\widehat{f}(x+\eps)|\bigr]
 \le K_x\sum_{k\in\Z}(1+|k|)^{p+1}(be^c)^{|k|}<\infty.
\end{equation}
The series converges because $be^c<1$. The same argument applies to
fixed unit shifts of $h_f$ and with $L$ in place of $\eps$, and hence
justifies all reindexing and iterated expectations below.

Define the finite-difference operator
\begin{equation}\label{eq:Q}
 (Q_bh)(y)=
 \frac{(1+b^2)h(y)-b h(y-1)-b h(y+1)}{(1-b)^2}.
\end{equation}
The discrete Laplace probabilities satisfy the explicit identity
\begin{equation}\label{eq:kernel-identity}
 (1+b^2)p_k-bp_{k-1}-bp_{k+1}
 =(1-b)^2\mathbf 1_{\{k=0\}}.
\end{equation}
For $k\ne0$, this follows from the geometric form of $p_k$. At $k=0$,
the left side is $p_0(1-b^2)=(1-b)^2$. Thus absolute convergence gives
\begin{align}
 \E[(Q_bh_f)(z+L)]
 &=\frac{1}{(1-b)^2}\sum_{k\in\Z}
  [(1+b^2)p_k-bp_{k-1}-bp_{k+1}]h_f(z+k)\notag\\
 &=h_f(z),\qquad z\in\R.\label{eq:discrete-inverse}
\end{align}
By \eqref{eq:recurrence},
\[
 h_f(y+1)+h_f(y-1)
 =2h_f(y)+f'(y+\tfrac12)-f'(y-\tfrac12),
\]
so \eqref{eq:untruncated-inverse} is exactly $\widehat{f}=Q_bh_f$. Independence,
\eqref{eq:integrability}, \eqref{eq:discrete-inverse}, and
\eqref{eq:tulap-uniform-step} now give
\[
 \E \widehat{f}(x+\eps)
 =\E_U\!\left[\E_L \widehat{f}(x+U+L)\right]
 =\E_U h_f(x+U)=f(x),
\]
completing the proof.
\end{proof}

\subsubsection{The Truncated Case}

Let $q\in(0,1)$ and let $\eps_0=L+U$ be untruncated Tulap noise, with $L$, $U$, $b$, and $p_k$ as above. Write $F_0$ for the
distribution function of $\eps_0$ and set
\[
a=F_0^{-1}(1-q/2)>0.
\]
The truncated Tulap distribution is defined by
\[
\eps_q\overset{d}{=}
(\eps_0\mid |\eps_0|\le a).
\]
Define
\[
m=\left\lceil a-\frac12\right\rceil,\qquad
s_j=j+\frac12\quad(0\le j<m),
\]
and
\[
\beta=\frac{p_m}{1-q},
\qquad
d_j=\frac{p_j-p_{j+1}}{1-q}\quad(0\le j<m).
\]
Here $m\ge0$, and sums indexed by $0\le j<m$ are interpreted as
zero when $m=0$. The density of $\eps_q$ admits the
representation
\begin{equation}\label{eq:truncated-density}
\rho_q(t)
=
\beta\mathbf 1_{\{|t|<a\}}
+\sum_{j=0}^{m-1}d_j\mathbf 1_{\{|t|<s_j\}},
\end{equation}
up to values at the endpoints. In particular,
\begin{equation}\label{eq:truncated-normalization}
2a\beta+2\sum_{j=0}^{m-1}s_jd_j=1.
\end{equation}

\begin{theorem}\label{thm:truncated-tulap}
For every $f\in C^1(\mathbb R)$, define $\widehat{f}$ initially by
\begin{equation}\label{eq:truncated-initial}
\widehat{f}(y)=f(0)+yf'(0),\qquad |y|\le a.
\end{equation}
Extend $\widehat{f}$ to $y>a$ recursively by
\begin{equation}\label{eq:truncated-forward}
\widehat{f}(y)
=
\widehat{f}(y-2a)+\frac{f'(y-a)}{\beta}
-\sum_{j=0}^{m-1}\frac{d_j}{\beta}
\bigl[\widehat{f}(y-a+s_j)-\widehat{f}(y-a-s_j)\bigr],
\end{equation}
and to $y<-a$ recursively by
\begin{equation}\label{eq:truncated-backward}
\widehat{f}(y)
=
\widehat{f}(y+2a)-\frac{f'(y+a)}{\beta}
+\sum_{j=0}^{m-1}\frac{d_j}{\beta}
\bigl[\widehat{f}(y+a+s_j)-\widehat{f}(y+a-s_j)\bigr].
\end{equation}
Then $\widehat{f}$ is a debiased estimator of $f$.
\end{theorem}

\begin{proof}
Set
\[
\eta=
\begin{cases}
2a,&m=0,\\
a-s_{m-1},&m\ge1.
\end{cases}
\]
Then $\eta>0$. For $y>a$, every argument of $\widehat{f}$ on the right-hand side of \eqref{eq:truncated-forward} belongs to $[-a,y-\eta]$. Hence, this equation extends $\widehat{f}$ successively to the right on intervals of length $\eta$. Similarly, for $y<-a$, every argument on the right-hand side of \eqref{eq:truncated-backward} belongs to $[y+\eta,a]$, so this equation extends $\widehat{f}$ successively to the left.

The extensions agree with the initial segment at its endpoints. Indeed, substituting \eqref{eq:truncated-initial} into the right-hand side of \eqref{eq:truncated-forward} at $y=a$ gives
\[
f(0)-af'(0)
+\frac{f'(0)}{\beta}
\left(1-2\sum_{j=0}^{m-1}s_jd_j\right)
=f(0)+af'(0),
\]
where the equality follows from
\eqref{eq:truncated-normalization}. The same calculation at
$y=-a$ verifies compatibility with \eqref{eq:truncated-backward}. Since $f'$ is continuous, the successive extensions are continuous.

Define
\[
H(x)=\E [\widehat{f}(x+\eps_q)].
\]
Continuity of $\widehat{f}$ and bounded support of $\eps_q$ imply absolute integrability for every $x$. By \eqref{eq:truncated-density},
\[
H(x)
=
\beta\int_{x-a}^{x+a}\widehat{f}(t)\,dt
+\sum_{j=0}^{m-1}d_j
\int_{x-s_j}^{x+s_j}\widehat{f}(t)\,dt.
\]
Therefore,
\begin{equation}\label{eq:truncated-derivative}
H'(x)
=
\beta\bigl[\widehat{f}(x+a)-\widehat{f}(x-a)\bigr]
+\sum_{j=0}^{m-1}d_j
\bigl[\widehat{f}(x+s_j)-\widehat{f}(x-s_j)\bigr].
\end{equation}
For $x>0$, equation \eqref{eq:truncated-forward} evaluated at $y=x+a$ implies that $H'(x)=f'(x)$. For $x<0$, the same conclusion follows from \eqref{eq:truncated-backward} evaluated at $y=x-a$. At $x=0$, it follows from \eqref{eq:truncated-initial} and \eqref{eq:truncated-normalization}.

Finally, symmetry of $\eps_q$ and \eqref{eq:truncated-initial} imply
\[
H(0)
=\E\bigl[f(0)+\eps_q f'(0)\bigr]
=f(0).
\]
Hence $H(x)=f(x)$ for every $x\in\mathbb R$, which completes the proof.
\end{proof}

\begin{remark}
The construction applies to strictly positive truncation parameters $q\in(0,1)$ and requires no growth restriction on $f$ beyond $f\in C^1(\mathbb R)$. It is a separate construction from the
untruncated case: the initialization \eqref{eq:truncated-initial} does not, in general, recover the estimator in Theorem \ref{thm:untruncated-tulap-main} as $q\downarrow0$.
\end{remark}

\subsection{Discrete Gaussian Distribution}

The discrete Gaussian distribution was introduced to the differential privacy literature by \cite{cks} as an analog of the typical Gaussian distribution tailored to integer-valued queries. This distribution featured prominently as part of the TopDown Algorithm used to protect the 2020 Decennial US Census \citep{AbowdEtAl2022TDA}.

Let $\eps$ be discrete Gaussian with mean zero and known parameter $\sigma>0$, i.e.,
\[
 \Pr(\eps=k)=p_k=\frac{q^{k^2}}{Z_q},\qquad
 q=e^{-1/(2\sigma^2)}\in(0,1),\qquad Z_q=\sum_{k\in\Z}q^{k^2}.
\]
For $c \ge 0$, define a class of functions with at most exponential growth
\[
\B_c=\{f:\Z\to\R:\ \norm f_c:=\sup_{x\in\Z}e^{-c|x|}|f(x)|<\infty\}.
\]
Clearly, this includes bounded functions when $c=0$ and all polynomials when $c>0$.
Define
\begin{equation}\label{eq:weights}
 P_q=\prod_{m\ge1}(1-q^{2m}),\qquad C_q=\frac{Z_q}{P_q^3},\qquad
 b_n=\sum_{r\ge0}(-1)^r q^{r(r+1)+(2r+1)n},\quad n\ge0,
\end{equation}
and
\[
a_n=C_q(-1)^n b_{|n|}, \quad n\in\Z.
\]

\begin{theorem}\label{thm:DGaussDebias}
For every $0\le c< 1/(2\sigma^2)$ and $f\in \B_c$, the unique debiased estimator in $\B_c$ is given by
\begin{equation}\label{eq:dgauss-inverse}
 \widehat{f}(y)=f(y)+\sum_{n\ge1}a_n\delta_n f(y),
\end{equation}
where
\[
\delta_n f(y)=f(y+n)-2f(y)+f(y-n), \quad n\ge 1, \quad y\in \Z.
\]
\end{theorem}

\begin{proof}
The alternating series in \eqref{eq:weights} has strictly decreasing
terms. Bounding it by its first term and shifting its index give
\begin{equation}\label{eq:rec}
 0<b_n\le q^n,\qquad b_n=q^n-q^{2n+1}b_{n+1},\quad n\ge0.
\end{equation}
By symmetry of $a_j$ and the recurrence above,
\begin{equation}\label{eq:arec}
 a_j-q^{2j+1}a_{j+1}=C_q(-1)^jq^j, \quad j\in\Z.
\end{equation}
Let $w_n=\sum_{k\in\Z}p_k a_{n-k}$ for $n\in\Z$.
Substituting \eqref{eq:arec} and then
reindexing $k-1$ as $k$ gives
\[
 Z_qw_n=q^{2n}Z_qw_n+
 C_q(-1)^nq^n\sum_{k\in\Z}(-1)^kq^{k^2-k}.
\]
The last sum is zero because terms $k$ and $1-k$ cancel. Thus, $w_n=0$ for $n\ne0$.
To compute $w_0$, reindex the series for $b_{|k|}$ to obtain
\[
 q^{k^2}a_k=C_q\sum_{r\ge|k|}(-1)^r q^{r(r+1)}.
\]
Consequently, Jacobi's identity gives
\begin{equation}\label{eq:normalization}
 w_0=\frac{C_q}{Z_q}\sum_{r\ge0}(2r+1)(-1)^r q^{r(r+1)}
     =\frac{C_qP_q^3}{Z_q}=1.
\end{equation}
Here the identity $\sum_{r\ge0}(2r+1)(-1)^r q^{r(r+1)}=P_q^3$
follows by differentiating Jacobi's triple product
\citep[Eq.~(20.5.9)]{dlmf} at $z=1$:
\[
 \sum_{k\in\Z}(-1)^kq^{k(k+1)}z^k
 =(1-z^{-1})P_q\prod_{m\ge1}(1-q^{2m}z)(1-q^{2m}/z).
\]
Pair the derivative's terms $k=r$ and $k=-r-1$ on the left. The derivative
on the right is $P_q^3$. All these sums and differentiations converge
absolutely locally around $z=1$.

We have therefore proved
\begin{equation}\label{eq:dgauss-kernel-identity}
 w_n = \sum_{k\in\Z}p_k a_{n-k}
 =\begin{cases}1,&n=0,\\0,&n\ne0.\end{cases}
\end{equation}
The coefficient bound in \eqref{eq:rec} gives
\[
 S_c:=\sum_{j\in\Z}|a_j|e^{c|j|}
 \le C_q\frac{1+qe^c}{1-qe^c}<\infty,\qquad
 M_c:=\sum_{k\in\Z}p_ke^{c|k|}<\infty.
\]
For any $u\in\B_c$, the double sums below are absolutely convergent:
\[
 \sum_{j\in\Z}\sum_{k\in\Z}|a_j|p_k|u(y-j-k)|
 \le \norm u_c e^{c|y|}S_cM_c<\infty.
\]
Summing \eqref{eq:dgauss-kernel-identity} over $n\in\Z$ and using
$\sum_{k\in\Z}p_k=1$ gives $\sum_{j\in\Z}a_j=1$.
Thus \eqref{eq:dgauss-inverse} equals $\widehat{f}(y)=\sum_{j\in\Z}a_jf(y-j)$ and
$\norm{\widehat{f}}_c\le S_c\norm f_c$. In particular,
$\E|\widehat{f}(x+\eps)|\le\norm{\widehat{f}}_c e^{c|x|}M_c<\infty$.
Using $p_k=p_{-k}$, absolute convergence, and \eqref{eq:dgauss-kernel-identity},
\[
 \E \widehat{f}(x+\eps)
 =\sum_{k\in\Z}p_k\sum_{j\in\Z}a_j f(x-k-j)
 =\sum_{n\in\Z}f(x-n)\sum_{k\in\Z}p_k a_{n-k}=f(x).
\]
To establish uniqueness, let $h\in\B_c$ also satisfy $\E h(x+\eps)=f(x)$ for every $x\in\Z$. Then the same rearrangement gives, for every $y\in\Z$,
\[
 \widehat{f}(y)=\sum_{j\in\Z}a_j f(y-j)
 =\sum_{j\in\Z}a_j\sum_{k\in\Z}p_k h(y-j-k)
 =\sum_{n\in\Z}h(y-n)\sum_{k\in\Z}p_k a_{n-k}=h(y).
\]
\end{proof}

\begin{remark}
We can express the coefficients $a_n$ in terms of special functions.
Let $\vartheta_j(z,q)$ denote the Jacobi theta functions, with nome $q$,
and define the infinite $q$-Pochhammer symbol by
$(a;Q)_\infty=\prod_{r=0}^{\infty}(1-aQ^r)$, $|Q|<1$, see \citet[Eqs.~(17.2.4), (20.2.3)]{dlmf}.
Then
\begin{equation}\label{eq:special}
 Z_q=\vartheta_3(0,q),\qquad P_q=(q^2;q^2)_\infty,\qquad
 C_q=\frac{\vartheta_3(0,q)}{(q^2;q^2)_\infty^3}
     =\frac{2q^{1/4}}{\vartheta_2(0,q)\vartheta_4(0,q)}.
\end{equation}
The last equality
uses $\vartheta_1'(0,q)=2q^{1/4}P_q^3
=\vartheta_2(0,q)\vartheta_3(0,q)\vartheta_4(0,q)$, see 
\citet[Eqs.~(20.4.2), (20.4.6)]{dlmf}.
\end{remark}

\noindent\textbf{Implementation}.
Since the expression \eqref{eq:dgauss-inverse} for the debiased estimator involves infinite series, we establish that an appropriate truncation of this series provides an approximation with an explicit guarantee.
Define
\begin{equation}\label{eq:approx}
 \widehat{f}_N(y)=f(y)+\sum_{n=1}^{N}a_n\delta_n f(y), \quad N\ge 0,
\end{equation}
where the sum is empty when $N=0$.

\begin{proposition}[Truncation bound]\label{prop:trunc}
Let $f\in\B_c$ for some $0\le c<1/(2\sigma^2)$. Fix $y\in\Z$ and suppose that
\begin{equation}\label{eq:envelope}
 |\delta_n f(y)|\le B_y e^{cn},\quad n\ge1
\end{equation}
for a known $B_y\ge0$. Then, for every integer $N\ge0$,
\begin{equation}\label{eq:dgauss-bound}
 \left|\widehat{f}(y)-\widehat{f}_N(y)\right| \le C_qB_y\frac{(qe^c)^{N+1}}{1-qe^c}.
\end{equation}
\end{proposition}
\begin{proof}
By \eqref{eq:rec}, $|a_n|=C_qb_n\le C_qq^n$ for $n\ge1$.
Since $qe^c<1$, by absolute convergence and \eqref{eq:envelope}, we have
\[
 |\widehat{f}(y)-\widehat{f}_N(y)|
 \le\sum_{n=N+1}^{\infty}|a_n|\,|\delta_n f(y)|
 \le C_qB_y\sum_{n=N+1}^{\infty}(qe^c)^n
 =C_qB_y\frac{(qe^c)^{N+1}}{1-qe^c},
\]
completing the proof.
\end{proof}
For any function $f\in\B_c$, one may always take $B_y=4\norm f_ce^{c|y|}$. In particular, if $f$ is bounded,
use $c=0$ and $B_y=4 \norm f_\infty$, giving the uniform bound
\[
 \sup_{y\in\Z}|\widehat{f}(y)-\widehat{f}_N(y)|\le 4C_q \norm f_\infty\frac{q^{N+1}}{1-q}.
\]

\section{Conclusion}\label{sec:conclusion}

This paper develops a general approach to unbiased estimation of functions of multiple differentially private statistics. This approach combines debiasing operators for individual arguments, allowing existing and newly derived operators to be combined flexibly across different noise distributions. The estimators are computed entirely in postprocessing, and so extend what analysts can estimate from private releases without incurring additional privacy loss.

We see several avenues for future work. Exact unbiasedness does not by itself control variance or guarantee an improvement in mean squared error. Understanding these tradeoffs could guide the choice of noise mechanisms and the allocation of privacy budgets.
Further work could also identify broader forms of adaptive query selection that permit conditional unbiasedness and develop uncertainty estimates that account for both privacy noise and numerical approximation.
Finally, it is of interest to derive conditions under which the estimators yielded by our approach are unique.

\section{Super Intelligence Use Statement}

This section documents the use of superintelligence (SI)\footnote{Executive Order 14434 section 2(a) requires employees of executive agencies in the US government to use the terms ``super intelligence'' and ``SI'' in place of ``artificial intelligence'' and ``AI'' in public communications.} in the preparation of this paper. The SI models used were OpenAI's GPT (versions 5.6 through 6.2) and Anthropic's Claude (versions 5.2 to 5.5).

The project originated with the authors' observation that the Laplace debiasing operator of \citet{CalmonEtAl2025Debiasing} can be obtained for a wider class of functions by a simpler argument.
The authors explored this observation and possible extensions of it with a variety of GPT models.
The primitive debiasing operators for the staircase, Tulap, and discrete Gaussian distributions in Section~\ref{sec:primDebias} were derived predominantly by Claude.
SI also produced a version of Theorem~\ref{thm:DebiasDependent} that did not allow for adaptivity. The authors extended this result to the adaptive setting and used the GPT models to check the extension and to assist in formalizing it.

The GPT models also contributed substantially to the literature review.
In particular, they determined that the extension of \citet{CalmonEtAl2025Debiasing} which originally motivated the project had already been established by \citet{WangEtAl2012} and \citet{PikeRen2014Laplace}. Finally, the GPT models and Claude assisted in drafting portions of the manuscript and in reviewing intermediate drafts for errors.

The authors have reviewed all SI-generated material and take full responsibility for the content of the paper.

\bibliographystyle{ecta}
\bibliography{references}

\newpage
\appendix
\renewcommand{\appendixpagename}{Appendix}
\appendixpage

\section{Primitive Debiasing Operators from Prior Work}\label{app:known}

\subsection{Laplace Distribution}

Let $\eps$ have the centered Laplace distribution with known
scale $b>0$, with density
\[
    p_b(u)=\frac{1}{2b}e^{-|u|/b},
    \qquad u\in\mathbb R.
\]

\begin{theorem}[Implication of {\citealp[Lemma 2.1]{PikeRen2014Laplace}}]
\label{thm:UnivDebiasLaplace}
Suppose $f\in C^1(\mathbb R)$, its derivative $f'$ is locally
absolutely continuous, and
\begin{equation}\label{eq:laplace-condition}
    \int_{\mathbb R} e^{-|u|/b}
    \bigl(|f'(u)|+|f''(u)|\bigr)\,du<\infty,
\end{equation}
where $f''$ denotes the second almost-everywhere derivative, extended by zero wherever that derivative does not exist. Then a debiased estimator is given by
\begin{equation}\label{eq:laplace-inverse}
    \widehat{f}(y)=f(y)-b^2f''(y).
\end{equation}
\end{theorem}

\begin{proof}
Fix $x\in\mathbb R$. Since
$e^{-|u-x|/b}\le e^{|x|/b}e^{-|u|/b}$,
condition \eqref{eq:laplace-condition} implies
\[
    \E|f'(x+\eps)|+\E|f''(x+\eps)|<\infty.
\]
Absolute continuity and Tonelli's theorem give
\[
    \E|f(x+\eps)|
    \le |f(x)|+b\,\E|f'(x+\eps)|<\infty,
\]
so $\widehat{f}(x+\eps)$ is integrable.
Applying \citet[Lemma 2.1]{PikeRen2014Laplace} to
$h(u)=f(x+u)$ yields
\[
    \E[f(x+\eps)]-f(x)
    =b^2\E[f''(x+\eps)],
\]
completing the proof.
\end{proof}

Condition \eqref{eq:laplace-condition} is equivalent to the integrability of $f'(x+\eps)$ and $f''(x+\eps)$ for every $x\in\mathbb R$. Under the stated regularity assumptions, a convenient sufficient condition for \eqref{eq:laplace-condition} is
\[
    |f'(u)|+|f''(u)|
    \le C(1+|u|)^m e^{c|u|}
    \quad\text{for almost every }u\in\mathbb R,
\]
for some $C<\infty$, $m\ge0$, and $0\le c<1/b$.
Hence, the theorem covers all polynomials and $f(u)=e^{tu}$ whenever $|t|<1/b$.

The correction \eqref{eq:laplace-inverse} is an established
result. \citet[Theorem 2]{WangEtAl2012} derive the same formula
in the context of quantile regression with measurement error.
The formulation above follows \citet{PikeRen2014Laplace}.
In differential privacy, \citet{HillebrandEtAl2023unbiased} develop recursive unbiased estimators for polynomials of Laplace-perturbed variables, while \citet[Section 3]{CalmonEtAl2025Debiasing} derive the
differential operator through deconvolution for tempered distributions.

The Laplace mechanism is a standard mechanism for pure DP.
For a real-valued query $q(d)$ with global sensitivity at most $\Delta>0$, releasing
$Y=q(d)+\eps$ with $b=\Delta/\epsilon$ gives
$(\epsilon,0)$-differential privacy
\citep[Theorem 3.6]{dwork2014}.

\subsection{Discrete Laplace Distribution}

Let $\eps$ have the discrete Laplace distribution
\[
 \Pr(\eps=k)=\frac{1-b}{1+b}\,b^{|k|},
 \qquad k\in\Z,
\]
where the parameter $b \in (0,1)$ is known \citep[Example 2.1]{ghosh2012}.

\begin{theorem}[\cite{HillebrandEtAl2026}, Theorem 1]
\label{thm:DLapDebias}
Suppose $f:\Z\to\R$ satisfies
\begin{equation}\label{eq:condition}
 \sum_{k\in\Z}b^{|k|}|f(x+k)|<\infty
 \qquad\text{for every }x\in\Z.
\end{equation}
The debiased estimator is given by
\begin{equation}\label{eq:dlap-inverse}
 \widehat{f}(y) =f(y)-\frac{b}{(1-b)^2}
       \bigl[f(y+1)-2f(y)+f(y-1)\bigr],
 \qquad y\in\Z.
\end{equation}
\end{theorem}

Condition \eqref{eq:condition} is equivalent to the integrability of $f(x+\eps)$.
It holds, in particular, for every bounded $f$.
The theorem is a restatement of the result in \cite[Section 2]{HillebrandEtAl2026}; its proof is given in their Appendix A.1.
For threshold targets, an earlier unbiased correction appears in \cite[Lemma 10]{ghazi2022}.

The discrete Laplace mechanism is a standard mechanism for pure differential privacy \cite{ghosh2012}. For an integer-valued query $q(d)$ of sensitivity at most one, releasing $Y=q(d)+\eps$ with $b=e^{-\epsilon}$ gives $(\epsilon,0)$-differential privacy \cite[Example 2.1]{ghosh2012}.

\subsection{Gaussian Distribution}
Let $\eps$ have the centered Gaussian distribution
\[
 \eps\sim N(0,\sigma^2),
\]
with the known standard deviation $\sigma>0$.

\begin{theorem}[\cite{stefanski1989}, Theorem 1 and Sections 2.1--2.3]
\label{thm:GaussDebias}
Suppose $f: \R \to \R$ can be extended to an entire function on the complex numbers and, for every $t\in\R$,
\begin{equation}\label{eq:gaussian-condition}
 \sum_{k=0}^{\infty}
 \frac{|f^{(k)}(t)|}{k!}(2\sigma^2)^{k/2}
 \Gamma\!\left(\frac{k}{2}+1\right)<\infty.
\end{equation}
Then the debiased estimator is given by
\begin{equation}\label{eq:gaussian-series}
 \widehat{f}(y)=\sum_{k=0}^{\infty} \frac{(-1)^k\sigma^{2k}}{2^k k!}\,f^{(2k)}(y).
\end{equation}
\end{theorem}

Condition \eqref{eq:gaussian-condition} is imposed on the analytic extension of $f$.
A simpler sufficient condition, formulated purely in terms of the function $f$, is the existence of constants \(C,A,B>0\) such that
\[
f\in C^\infty(\mathbb R), \qquad |f^{(m)}(x)|\le C A^m e^{B|x|}
\quad\text{for all }x\in\mathbb R,\ m\ge0.
\]
Related unbiased corrections are studied by \citet{nakamura1990} and, for semiparametric regression, by \citet{maity2011}.

The estimator \eqref{eq:gaussian-series} can be approximated using derivatives at the observed $y$ by retaining finitely many terms.
\citet[Section 2.3]{stefanski1989} discusses finite derivative expansions as approximations.

Gaussian noise is a standard mechanism for differential privacy. \citet[Appendix A]{dwork2014} give its classical sensitivity-based calibration; \citet[Section 3]{balle2018} give analytical calibration using the Gaussian distribution function.

\subsection{Uniform Distribution}
\cite{GengEtAl2019Optim} show that, for certain values of $\delta$ under $(0,\delta)$-DP, the uniform noise distribution optimizes $l^p$ loss functions for real-valued queries.

Let $\eps$ have the uniform distribution on the interval $[-a,a]$, where $a>0$ is known.
For $y\in\R$, define
\begin{equation}\label{eq:unif-coordinates}
 n(y)=\left\lfloor\frac{y}{2a}+\frac12\right\rfloor,\qquad
 r(y)=y-2a\,n(y)\in[-a,a).
\end{equation}
The result below is due to \citet{novak1986unsmoothing}.

\begin{theorem}\label{thm:UnifDebias}
For every $f\in C^1(\R)$, a debiased estimator is given by
\begin{equation}\label{eq:univariate-uniform-inverse}
 \widehat{f}(y)=f(0)+r(y)f'(0)+2a
 \begin{cases}
 \displaystyle\sum_{j=0}^{n(y)-1}f'\bigl(r(y)+(2j+1)a\bigr),&n(y)>0,\\[6pt]
 0,&n(y)=0,\\[3pt]
 \displaystyle-\sum_{j=n(y)}^{-1}f'\bigl(r(y)+(2j+1)a\bigr),&n(y)<0.
 \end{cases}
\end{equation}
\end{theorem}

\begin{proof}
Since a shift by $2a$ leaves $r(y)$ unchanged and increases $n(y)$ by one, we have
\begin{equation}\label{eq:univariate-uniform-recurrence}
 \widehat{f}(y+2a)-\widehat{f}(y)=2a f'(y+a),
\end{equation}
including when $n(y)=-1$ and $n(y)=0$.
For $y \in [-a,a)$, $\widehat{f}(y)=f(0)+yf'(0)$.
For $y=a$, the expression from the next interval is
$f(0)-af'(0)+2af'(0)=f(0)+af'(0)$, matching the left limit.
The same matching holds at $y=-a$, and the recurrence propagates it to
every other boundary.
Since $f'$ is continuous, $\widehat{f}$ is continuous, and hence is bounded on $[x-a,x+a]$, establishing $\E|\widehat{f}(x+\eps)|<\infty$.

Now, define
\[
 H(x)=\E[\widehat{f}(x+\eps)]= \frac1{2a}\int_{x-a}^{x+a}\widehat{f}(t)\,dt.
 \]
Continuity and \eqref{eq:univariate-uniform-recurrence} give
\[
 H'(x)=\frac{\widehat{f}(x+a)-\widehat{f}(x-a)}{2a}=f'(x).
\]
Besides,
\[
 H(0)=\frac1{2a}\int_{-a}^{a}[f(0)+tf'(0)]\,dt=f(0).
\]
Therefore, $H(x)=f(x)$ for every $x$, completing the proof.
\end{proof}

\end{document}